\documentclass[aps,prd,onecolumn,notitlepage,11pt,nofootinbib,amsmath,amssymb]{revtex4-2}
\usepackage{graphicx,bm,placeins}
\usepackage[hidelinks]{hyperref}
\graphicspath{{figures/}}
\newcommand{\dd}{\mathrm{d}}
\newcommand{\Ms}{M_{\rm i}}
\newcommand{\ai}{a_{\rm i}}
\newcommand{\Tgas}{T_{\rm k}}
\newcommand{\Planck}{\textit{Planck}}
\makeatletter
\def\@hangfrom@appendix#1#2#3{#1#2\quad#3}
\makeatother
\begin{document}
\title{Probing the birth spin of primordial black holes with the dark-age 21 cm monopole}
\author{Zixuan Xu}
\email{zixuanxu2010@gmail.com}
\affiliation{Department of Mathematics and Physics, Luoyang Institute of Science and Technology, Luoyang, Henan 471023, China}
\makeatletter\def\frontmatter@date@produce#1{}\makeatother
\begin{abstract}
At fixed birth mass and abundance, rapidly rotating primordial black holes (PBHs) can heat neutral hydrogen more strongly than nonrotating PBHs, while a higher abundance can produce a similar change in the dark-age 21 cm absorption trough.
We test whether the dark-age 21 cm monopole can distinguish these effects by following the mass and spin evolution of monochromatic PBH populations with birth masses from $10^{15}$ to $10^{18}\,\mathrm g$, using the same histories to predict both gas heating and the diffuse photon background.
For an ideal radiometer observing from 10 to 45 MHz for 1000 live hours, a five-parameter foreground fit absorbs most of the spectral change and leaves no improvement over the combined abundance bound from diffuse photons and the dark matter density.
Over $10^5$ live hours from 7 to 50 MHz, however, heating by rapidly rotating PBHs can leave a detectable signal.
Even at the same birth mass, a more abundant population of nonrotating PBHs that satisfies Galactic photon and 511~keV bounds can reproduce such a signal within the noise.
The monopole can thus reveal PBH heating without determining the birth spin.
\end{abstract}
\maketitle
\raggedbottom


\section{Introduction}
During the dark ages, before the first stars form, neutral hydrogen cools below the temperature of the cosmic microwave background (CMB).
The spin temperature of hydrogen describes the relative populations of its two hyperfine levels.
Collisions drive the spin temperature toward the gas temperature \cite{Field58}, so cold hydrogen absorbs CMB photons at the 21 cm transition \cite{Loeb04}.
Each observed frequency probes a different redshift, and the broad absorption trough in the sky-averaged spectrum, or 21 cm monopole, therefore records the thermal history of the gas.

Primordial black holes (PBHs) inject energy into this gas through Hawking radiation \cite{Hawking75}.
The resulting heating and ionization change the depth and shape of the absorption trough \cite{Mack,Koivu}.
At fixed mass, a rapidly rotating PBH emits more photons than a nonrotating one \cite{Page2}.
These photons contribute to the diffuse background, which constrains the PBH abundance \cite{GammaPBH}.
As a PBH evaporates, it loses mass and angular momentum \cite{Page2,Cheek}.
The dark-age gas and the present-day diffuse photon background can thus probe different stages of its spin evolution.

At a specified PBH mass and spin, the absorption depth at a given redshift can constrain the abundance.
Previous forecasts have used this approach during the dark ages \cite{Saha} and near redshift $z=17$ at cosmic dawn \cite{Natwariya,Cang22}.
Fits to the full absorption profile at cosmic dawn have also constrained heating by nonrotating PBHs \cite{Mittal}.
Increasing the spin at fixed mass can tighten an abundance limit \cite{Cang22}.
Inferring the spin from a heating signal poses a separate problem, because a lower mass or a higher abundance can also increase the heating rate \cite{Natwariya,Cang22}.

The frequency dependence of the 21 cm signal carries information about the heating history.
Recovering this information requires fitting the much brighter radio foreground.
Even fitting the amplitude of a foreground with a fixed spectral shape can absorb part of the dark-age signal \cite{Mondal}.
With a five-parameter foreground, cosmological models with similar absorption profiles can be difficult to distinguish \cite{Yoshiura}.
Detecting PBH heating and constraining the birth spin therefore require separating the effect of PBH evaporation on the absorption trough from changes in the foreground, while accounting for independent abundance bounds.

In this paper we test whether the dark-age 21 cm monopole can tighten PBH abundance bounds or identify the birth spin for monochromatic PBH populations with birth masses from $10^{15}$ to $10^{18}\,\mathrm g$.
We follow the mass and spin evolution of each population, using the same history to predict both dark-age gas heating and the diffuse photon background.
First, we compare the projected abundance limit from the monopole with independent bounds from diffuse photons, the CMB, and the dark matter density, both with a fixed foreground and with a five-parameter foreground fit.
Next, we test for detectable PBH heating by fitting a model without PBHs (the no-PBH model) to the simulated spectrum of each rapidly rotating (Kerr) population.
Finally, to test whether a detectable heating signal distinguishes birth spin from abundance, we fit a single fixed population of nonrotating (Schwarzschild) PBHs that satisfies Galactic photon and 511~keV bounds to each Kerr spectrum with detectable heating.

Section~\ref{sec:evaporation} describes how PBH evaporation modifies the dark-age absorption trough.
In Sec.~\ref{sec:model} we introduce the abundance bounds and the radio forecast.
Section~\ref{sec:results} presents the results on PBH abundance and birth spin.
We discuss their implications and conclude in Sec.~\ref{sec:discussion}.


\section{Evaporating primordial black holes and the 21 cm signal}\label{sec:evaporation}


\subsection{Hawking emission and spin evolution}
A Kerr black hole of mass $M$ and angular momentum $J$ has dimensionless spin $a=cJ/(GM^2)$.
For $b=\sqrt{1-a^2}$, the horizon angular velocity is $\Omega_{\rm H}=ac^3/[2GM(1+b)]$.
The Hawking temperature satisfies $k_{\rm B}T_{\rm H}=\hbar c^3 b/[4\pi GM(1+b)]$ \cite{Hawking75,Page2}.
Here $c$ is the speed of light, $G$ is Newton's gravitational constant, $k_{\rm B}$ is Boltzmann's constant, and $\hbar$ is the reduced Planck constant.
For species $j$ of spin $s_j$, the differential rate of primary emission at total energy $E$ is \cite{Page2,BH1,Cang22}
\begin{equation}
 \frac{\dd^2 N_j^{\rm pri}}{\dd E\,\dd t}
 =\frac{g_j}{2\pi\hbar}\sum_{\ell,m}
 \frac{\Gamma_{j\ell m}(E,M,a)}
 {\exp[(E-m\hbar\Omega_{\rm H})/(k_{\rm B}T_{\rm H})]-(-1)^{2s_j}} .
 \label{eq:kerr}
\end{equation}
Here $N_j^{\rm pri}$ counts the primary particles and $t$ is cosmic time.
The labels $\ell$ and $m$ specify the angular mode and its projection along the rotation axis.
For each mode $(\ell,m)$, the $g_j$ internal states of species $j$ share the same greybody factor $\Gamma_{j\ell m}$ (absorption coefficient).
The two photon polarizations give $g_\gamma=2$.
We count electrons and positrons separately, with $g_{e^-}=g_{e^+}=2$.
For bosons with $E<m\hbar\Omega_{\rm H}$, both the greybody factor and the denominator are negative.
These superradiant modes enhance photon emission at large spin \cite{Page2}.

Each emitted particle carries energy $E$ and angular momentum $m\hbar$ along the rotation axis.
We denote the contribution of mode $(\ell,m)$ to Eq.~\eqref{eq:kerr}, including $g_j$, by $\dot n_{j\ell m}(E)$.
Dots denote time derivatives.
Conservation of energy and angular momentum implies \cite{Page2,BH1,Cheek}
\begin{align}
 \dot M&=-\frac{1}{c^2}\sum_{j,\ell,m}\int \dd E\,E\,\dot n_{j\ell m}(E),\qquad
 \dot J=-\sum_{j,\ell,m}\int \dd E\,m\hbar\,\dot n_{j\ell m}(E),\nonumber\\
 \dot a&=\frac{c\dot J}{GM^2}-2a\frac{\dot M}{M}.
 \label{eq:loss}
\end{align}
We evolve each PBH from its birth mass $\Ms$ and birth spin $\ai$.
The loss rates include photons, gravitons, neutrinos, electrons, muons, and the three pions.
We include antileptons and neglect accretion and mergers.
Cosmic time and redshift $z$ obey $\dd t/\dd z=-1/[(1+z)H(z)]$.
We take the Hubble expansion rate $H(z)$ from a flat cosmology fit to \Planck~2018 and baryon acoustic oscillations~\cite{Planck18}.

In BlackHawk 3.0 we adopt a threshold approximation \cite{BH1,BH3}.
We use massless greybody factors above the rest energy of each species and set the emission rate to zero below it.
At fixed spin, $T_{\rm H}$ is inversely proportional to $M$, so electrons from more massive PBHs can emerge close to threshold, where their mass modifies the transmission coefficients \cite{KerrDirac}.
For secondary emission, BlackHawk adds photons from final-state radiation and uses Hazma tables for pion and muon decays \cite{BH2,Hazma}, yielding the inclusive spectra per PBH $\dd^2 N_j/(\dd E\,\dd t)$.

Each population has a single birth mass $\Ms$ and a single birth spin $\ai$.
We adopt the birth mass range $10^{15}\,\mathrm g\leq\Ms\leq10^{18}\,\mathrm g$ used in an earlier dark-age 21 cm forecast \cite{Saha}.
The grid spans $0\leq\ai\leq0.99$ with finer spacing at high spin, where photon emission rises steeply \cite{Page2,GammaPBH}.
We refer to populations with $0.90\leq\ai\leq0.99$ as rapidly rotating.
The abundance $f$ is the fraction of dark matter that PBHs would constitute today if they retained their birth masses.

We denote the present dark matter density by $\rho_{{\rm dm},0}$.
Conservation of PBH number fixes the emission rate $Q_j$ per unit proper volume and energy \cite{Cang22,CheekJoint},
\begin{equation}
 Q_j(E,z)=\frac{f\rho_{{\rm dm},0}(1+z)^3}{\Ms}
 \frac{\dd^2 N_j[E,M(z),a(z)]}{\dd E\,\dd t}.
 \label{eq:source}
\end{equation}
The factor $1/\Ms$ converts the density inferred from $f$ into a number density.
The instantaneous mass and spin determine the spectrum of each PBH.
At fixed spin, the power in relativistic species scales approximately as $M^{-2}$ per PBH \cite{Page1,Page2}.
While $M\simeq\Ms$, the corresponding power per unit dark matter mass scales as $f/\Ms^3$.
A lighter or more abundant population can therefore compensate for a lower spin.


\subsection{Energy deposition and gas evolution}
Photons, electrons, and positrons can deposit their energy long after emission.
We follow the electromagnetic cascade with DarkHistory \cite{Slatyer,DH}.
We start from the standard recombination history at time $t_{\rm in}$, defined by $1+z(t_{\rm in})=1200$.
For species $j$ injected at time $t'$ with energy $E$, we use a deposition kernel $K_{uj}(t,t',E)$ that gives the fraction of the injected energy deposited in channel $u$ per unit time at $t$.
PBHs and hydrogen nuclei dilute at the same rate as the Universe expands.
We therefore divide the injection rate by the proper number density of hydrogen nuclei $n_{\rm H}(t')$ at injection.
The deposited power per hydrogen nucleus in channel $u$ is
\begin{equation}
 q_u(t)=\sum_{j=\gamma,e^-,e^+}
 \int_{t_{\rm in}}^t \dd t'\int\dd E\,
 \frac{E Q_j[E,z(t')]}{n_{\rm H}(t')}\,K_{uj}(t,t',E).
 \label{eq:deposition}
\end{equation}
Equation~\eqref{eq:deposition} uses the total energy $E$.
PBHs emit equal numbers of electrons and positrons, and BlackHawk tabulates the sum of their spectra.
We follow the cooling of each lepton with kinetic energy $E_{\rm kin}=E-m_ec^2$, where $m_e$ is the electron mass, while annihilation photons carry the remaining $2m_ec^2$ per pair \cite{DH}.
For photons we use $E_{\rm kin}=E$.

The ionization state of the gas affects the deposition kernels.
We evolve the ionized hydrogen fraction $x_{\rm HII}$ and the gas kinetic temperature $\Tgas$ together.
The powers $q_{\rm Hion}$, $q_{\rm exc}$, and $q_{\rm heat}$ describe hydrogen ionization, excitation, and heating, respectively.
We assign low-energy photoionization to hydrogen \cite{DH}.
The low-energy electron tables distinguish Ly$\alpha$ production from two-photon decay \cite{MEDEA,Galli13}.
At high energies we treat the combined hydrogen and helium channels as hydrogen ionization and excitation \cite{DH,Stone02}.

With the hydrogen ionization energy $E_{\rm H}\simeq 13.6\,\mathrm{eV}$ and the Ly$\alpha$ energy $E_\alpha\simeq 10.2\,\mathrm{eV}$, the evolution equations are \cite{DH,Cang22}
\begin{align}
 \frac{\dd x_{\rm HII}}{\dd t}
 &=\left(\frac{\dd x_{\rm HII}}{\dd t}\right)_{\rm at}
      +\frac{q_{\rm Hion}}{E_{\rm H}}+(1-C_{\rm H})\frac{q_{\rm exc}}{E_\alpha},
 \label{eq:ionization}\\
 \frac{\dd \Tgas}{\dd t}&=-2H\Tgas+\Gamma_{\rm C}(T_\gamma-\Tgas)
    +\frac{2 q_{\rm heat}}{3k_{\rm B}(1+y_{\rm He}+x_e)} .
 \label{eq:thermal}
\end{align}
In the three-level atom approximation, the atomic term $(\dd x_{\rm HII}/\dd t)_{\rm at}$ includes recombination at $\Tgas$ and photoionization by the CMB \cite{Peebles68,DH,HyRecII}.
A hydrogen atom in the $n=2$ state reaches the ground state before photoionization with probability $C_{\rm H}$.
The fraction $1-C_{\rm H}$ of excitations therefore contributes to ionization.

The number densities of helium nuclei and free electrons are $n_{\rm He}$ and $n_e$, respectively.
The helium abundance by number is $y_{\rm He}=n_{\rm He}/n_{\rm H}$.
We include the unperturbed ionization history of helium in the free-electron fraction $x_e=n_e/n_{\rm H}$.
Compton scattering couples the gas to the CMB at temperature $T_\gamma=T_{\gamma,0}(1+z)$, with $T_{\gamma,0}=2.7255\,\mathrm K$ today \cite{Fixsen09}.
The coupling rate is $\Gamma_{\rm C}=8\sigma_{\rm T}u_\gamma x_e/[3m_ec(1+y_{\rm He}+x_e)]$, where $\sigma_{\rm T}$ is the Thomson cross section and $u_\gamma$ is the CMB energy density \cite{DH}.


\subsection{The 21 cm absorption trough}
Collisions and Ly$\alpha$ scattering couple the hydrogen spin temperature $T_s$ to $\Tgas$ \cite{Furl06,Wouthuysen52,Field58}.
The hyperfine transition has rest frequency $\nu_{21}\simeq 1420.4\,\mathrm{MHz}$ and spontaneous decay rate $A_{10}=2.85\times10^{-15}\,\mathrm{s}^{-1}$ \cite{Loeb04,Furl06}.
In temperature units the splitting is $T_*=2\pi\hbar\nu_{21}/k_{\rm B}$.
For collisions the coupling coefficient is
\begin{equation}
 x_c=\frac{T_*}{A_{10}T_\gamma}
 \left[n_{\rm HI}\kappa_{\rm HH}(\Tgas)+n_e\kappa_{e{\rm H}}(\Tgas)+n_p\kappa_{p{\rm H}}(\Tgas)\right].
 \label{eq:collisions}
\end{equation}
Neutral hydrogen atoms, electrons, and protons have densities $n_{\rm HI}=(1-x_{\rm HII})n_{\rm H}$, $n_e$, and $n_p=x_{\rm HII}n_{\rm H}$.
Their respective rate coefficients for spin de-excitation are $\kappa_{\rm HH}$, $\kappa_{e{\rm H}}$, and $\kappa_{p{\rm H}}$ \cite{Zygelman05,Furl06,FF07,FP07}.

The ionization history and the spin temperature depend on ultraviolet photons in different ways.
Equation~\eqref{eq:ionization} counts the excitation power $q_{\rm exc}=q_{\rm dir}+q_{\rm UV}$ locally \cite{DH}.
Here $q_{\rm dir}$ is the power in direct excitations and $q_{\rm UV}$ is the power in photons between $E_\alpha$ and $E_{\rm H}$.
For spin coupling we count these photons when they first redshift into a Lyman resonance.
For the resonance with principal quantum number $n$, the arrival rate per hydrogen nucleus is $\dot N_n$.
The subsequent cascade produces a Ly$\alpha$ photon with probability $p_n$ \cite{PF06}.

Recombination also produces Ly$\alpha$ photons, even in the absence of PBHs.
We use the case B recombination coefficient $\alpha_{\rm B}$ \cite{DH,HyRecII}.
We estimate the mean number $B_\alpha$ of Ly$\alpha$ photons per recombination \cite{HyLight}.
The total Ly$\alpha$ production rate $\dot N_\alpha$ per hydrogen nucleus is
\begin{equation}
 \dot N_\alpha=\frac{q_{\rm dir}}{E_\alpha}
 +\sum_{n\ge2}p_n\dot N_n
 +B_\alpha(\Tgas)\,\alpha_{\rm B}(\Tgas)\,n_e x_{\rm HII}.
 \label{eq:yield}
\end{equation}

As photons redshift through the Ly$\alpha$ line at $\nu_\alpha=E_\alpha/(2\pi\hbar)$, the production rate sets the photon intensity.
The Ly$\alpha$ coupling coefficient is \cite{Chen04,Hirata06,Chuzhoy06,Koivu}
\begin{equation}
 x_\alpha=\frac{S_\alpha}{J_c}\,
 \frac{c\,n_{\rm H}\dot N_\alpha}{4\pi H(z)\nu_\alpha}.
 \label{eq:excitation}
\end{equation}
We use the reference photon intensity $J_c=1.12\times10^{-10}[(1+z)/20]\,\mathrm{cm^{-2}\,s^{-1}\,sr^{-1}\,Hz^{-1}}$ \cite{Koivu}.
For $T=\Tgas/(1\,\mathrm K)$ the factor $S_\alpha=\exp[-0.37\sqrt{1+z}\,T^{-2/3}]/(1+0.4/T)$ includes both the line profile and color temperature corrections \cite{Hirata06,Chuzhoy06,Koivu}.

The CMB contribution to $T_s$ has a weight $x_\gamma$ averaged over the 21 cm line.
The optical depth $\tau_{21}$ depends on $T_s$, so the spin temperature satisfies the implicit relation \cite{Hirata06,Chuzhoy06,Venumadhav}
\begin{equation}
 T_s^{-1}=\frac{x_\gamma/T_\gamma+(x_c+x_\alpha)/\Tgas}{x_\gamma+x_c+x_\alpha},
 \qquad x_\gamma=\frac{1-e^{-\tau_{21}}}{\tau_{21}} .
 \label{eq:spin-temperature}
\end{equation}
In the optically thin limit $x_\gamma$ approaches unity.

For homogeneous gas in the Hubble flow, we obtain the optical depth and differential brightness temperature at the observed frequency $\nu=\nu_{21}/(1+z)$ \cite{Furl06,Koivu,Venumadhav}
\begin{equation}
 \tau_{21}=\frac{3c^3 A_{10}T_* n_{\rm HI}}{32\pi\nu_{21}^3 T_s H(z)},
 \qquad T_{21}(\nu)=\frac{T_s-T_\gamma}{1+z}(1-e^{-\tau_{21}}).
 \label{eq:brightness}
\end{equation}
We solve Eqs.~\eqref{eq:spin-temperature} and \eqref{eq:brightness} together at each redshift.
We assume star-free gas with the CMB as its only radio background and neglect gas heating by Ly$\alpha$ recoil and the 21 cm transition \cite{Koivu,Venumadhav}.
When $\Tgas<T_\gamma$, stronger coupling draws $T_s$ toward the colder gas and deepens absorption.
Heating reduces the temperature contrast that drives this effect \cite{Furl06}.


\section{Observational constraints and radio forecast}\label{sec:model}


\subsection{Abundance ceilings}
The diffuse X-ray and gamma-ray background constrains the PBH abundance.
For the photon spectrum we use the same PBH mass and spin histories as for gas heating.
We integrate from last scattering to the present and neglect attenuation \cite{GammaPBH,Planck18}.
The extragalactic photon number intensity per unit observed energy $E_0$ is \cite{GammaPBH,Isatis}
\begin{equation}
 \Phi_\gamma(E_0,f)=\frac{c f\rho_{{\rm dm},0}}{4\pi\Ms}
 \int_0^{1100}\frac{\dd z}{H(z)}
 \frac{\dd^2N_\gamma[(1+z)E_0,M(z),a(z)]}{\dd E\,\dd t}.
 \label{eq:igrb}
\end{equation}
The factor $1+z$ from $\dd E/\dd E_0$ cancels the time dilation.
We include photons emitted at the source and neglect subsequent positron annihilation in Eq.~\eqref{eq:igrb} \cite{Iguaz,Korwar}.

We use the Isatis compilation \cite{Isatis}.
The data combine HEAO-1 and balloon measurements \cite{HEAO1,Fukada75} with those from COMPTEL \cite{COMPTEL,Kappadath96}, EGRET \cite{EGRET}, and the \textit{Fermi} Large Area Telescope \cite{FermiLAT}.
The \textit{Fermi} data use Galactic foreground model A and exclude resolved sources.

In each bin $l$ of width $\Delta E_l$, we take the full measured central intensity $I_l$ as the nominal ceiling on the PBH contribution, without subtracting astrophysical backgrounds \cite{Carr10,GammaPBH,Isatis}.
The tightest bin with a positive prediction sets the extragalactic photon ceiling $f_\gamma$.
We combine it with the CMB ceiling $f_{\rm CMB}$, which includes the dark matter density bound $f\leq1$.
We denote the combined ceiling by $f_{\rm joint}(\Ms,\ai)$.
Averaging the differential intensity in each bin at $f=1$ gives
\begin{equation}
 \overline{\Phi}_{\gamma l}=\frac{1}{\Delta E_l}\int_l\dd E_0\,\Phi_\gamma(E_0,1),\qquad
 f_\gamma=\min_{l:\,\overline{\Phi}_{\gamma l}>0}\frac{I_l}{\overline{\Phi}_{\gamma l}},\qquad
 f_{\rm joint}=\min(f_{\rm CMB},f_\gamma).
 \label{eq:gamma-cap}
\end{equation}
We project the birth spectra onto the principal components of the CMB response to long-lived dark matter decay \cite{XuPC}.
This approximation for $f_{\rm CMB}$ relies on the sensitivity of the CMB to ionization near $z\sim300$.
At that epoch the PBHs retain nearly their birth masses and spins.
Their power per proper volume scales approximately as $(1+z)^3$, as for long-lived decays.
On this grid the photon and density bounds alone set $f_{\rm joint}=\min(1,f_\gamma)$.
For each population we sample the same range $0\leq f/f_{\rm joint}\leq1$; equal values of this ratio can correspond to different abundances $f$ because the ceiling depends on birth mass and spin.

For the spin test we consider two additional Galactic constraints.
We obtain the abundance ceiling $f_{\rm EG+halo}$ by adding the minimum photon intensity from the Galactic halo to the extragalactic intensity \cite{Iguaz}.
We also use the longitude profile of the 511~keV annihilation line measured by INTEGRAL/SPI \cite{GalSPI,GalErr}.
If the PBH mass today is $M_0=M(z=0)$, number conservation gives the present dark matter fraction $f_0=fM_0/\Ms$.
The Appendix describes the CMB and Galactic tests.

\subsection{The sky spectrum and thermal noise}
We adopt two exposures used in dark-age forecasts, 1000 and $10^5$ live hours \cite{Mondal,Yoshiura}.
An ideal radiometer measures one polarization in 0.25 MHz channels to resolve the absorption profile.
For the reference observation of 1000 live hours, we cover the trough and its flanks from 10 to 45 MHz ($31\lesssim z\lesssim141$).
For the longer exposure, the wider band from 7 to 50 MHz samples more of both flanks ($27.4\lesssim z\lesssim202$).
Both bands lie within the design range of the Lunar Surface Electromagnetics Experiment at Night \cite{LuSEE}.
We assume that stellar radiation remains negligible down to $z\simeq27.4$.

Galactic free-free absorption affects both the foreground and the 21 cm signal.
For optical depth $\tau_\nu=F[\nu/(1\,\mathrm{MHz})]^{-2.1}$ the transmission through the Galaxy is $\mathcal T(\nu,F)=e^{-\tau_\nu}$.
Here $F$ is the optical depth at 1 MHz.
In terms of $u_\nu=\nu/(10\,\mathrm{MHz})$, the foreground brightness temperature is \cite{Yoshiura,Cane}
\begin{equation}
 T_{\rm fg}(\nu,\bm\theta)=
 T_{\rm G} u_\nu^{-2-\alpha}\frac{1-\mathcal T}{\tau_\nu}
 + T_{\rm eg}u_\nu^{-2-\beta}\mathcal T .
 \label{eq:fgmodel}
\end{equation}
Galactic synchrotron emission mixes with the absorbing gas.
Extragalactic emission, the CMB, and the 21 cm signal pass through the full column.
The temperatures $T_{\rm G}$ and $T_{\rm eg}$ normalize the unabsorbed Galactic and extragalactic components at 10 MHz.
Their specific intensities scale as $\nu^{-\alpha}$ and $\nu^{-\beta}$, respectively.
We assume an achromatic beam and the same high-latitude sky in every band.
The five foreground parameters $\bm\theta=(T_{\rm G},T_{\rm eg},\alpha,F,\beta)$ have fiducial values $\bm\theta_0=(2.45\times10^5\,\mathrm{K},5.5\times10^4\,\mathrm{K},0.515,5,0.8)$ \cite{Yoshiura,Cane}.

For the thermal noise we approximate the system temperature by the fiducial foreground plus a $600\,\mathrm{K}$ receiver contribution \cite{Yoshiura}.
We average its square uniformly over channel $i$ and denote the channel average by $\langle\cdot\rangle_i$.
The noise is independent between channels.
For channel width $B_i$ in Hz and exposure $t_{\rm live}$ in seconds, the thermal noise variance $\sigma_i^2$ is
\begin{equation}
 \sigma_i^2=\frac{\langle[T_{\rm fg}(\nu,\bm\theta_0)+600\,\mathrm{K}]^2\rangle_i}{B_i t_{\rm live}} .
 \label{eq:noise}
\end{equation}

\subsection{Abundance limits and spin discrimination}
Model $A$ supplies the trial spectrum and model $B$ generates the noiseless data.
Their differential 21 cm brightness temperatures are $T_A$ and $T_B$, respectively.
We define the channel temperature $d_i$ and the signed residual $R_i$ (trial minus data) by
\begin{align}
 d_i(\bm\theta,A)&=\langle T_{\rm fg}(\nu,\bm\theta)+\mathcal T(\nu,F)(T_{\gamma,0}+T_A)\rangle_i,\nonumber\\
 R_i(\bm\theta,A,B)&=d_i(\bm\theta,A)-d_i(\bm\theta_0,B).
 \label{eq:residual}
\end{align}
The parameters $\bm\theta$ control the trial foreground and the attenuation of $T_{\gamma,0}+T_A$.
For a fixed foreground, the allowed set $\Theta$ contains only $\bm\theta_0$.
For a fitted foreground, $\Theta$ spans the adopted ranges of all five parameters \cite{Yoshiura}, namely $T_{\rm G}\in[1.95,2.95]\times10^5\,\mathrm{K}$, $T_{\rm eg}\in[5.0,6.0]\times10^4\,\mathrm{K}$, $\alpha\in[0.4,0.6]$, $F\in[4,6]$, and $\beta\in[0.5,1.0]$.
In all five-parameter fits, the best-fit parameters lie strictly within these ranges.

Uncertainty in the cosmological parameters correlates the channels.
We use the covariance $\bm\Sigma$ of $\bm p=(\Omega_{\rm b}h^2,\Omega_{\rm cdm}h^2,H_0,Y_{\rm He})$ from the \Planck~2018 chains with lensing and baryon acoustic oscillations \cite{Planck18}.
Our fiducial cosmology has $\Omega_{\rm b}h^2=0.02242$, $\Omega_{\rm cdm}h^2=0.11934$, $H_0=67.66\,\mathrm{km\,s^{-1}\,Mpc^{-1}}$, and $Y_{\rm He}=0.245$.
Here $\Omega_{\rm b}h^2$ and $\Omega_{\rm cdm}h^2$ are the physical baryon and cold dark matter densities.
The present expansion rate $H_0$ defines $h=H_0/(100\,\mathrm{km\,s^{-1}\,Mpc^{-1}})$.
Big bang nucleosynthesis fixes the helium mass fraction $Y_{\rm He}$.

The no-PBH model $0$ retains the standard absorption trough.
For this model we evaluate $L_{i\mu}=\partial d_i(\bm\theta_0,0)/\partial p_\mu$ at the fiducial cosmology.
The index $\mu$ labels the four parameters in $\bm p$.
We propagate the cosmological uncertainties linearly through $\bm L$ to obtain their contribution to the channel covariance $\bm V$.
This covariance is the same for all models at a given band and exposure.
For the residual vector $\bm R=(R_i)$ we define the noise-weighted squared distance $q(A,B)$ by
\begin{equation}
 V_{ij}=\delta_{ij}\sigma_i^2+(\bm L\bm\Sigma\bm L^{\mathsf T})_{ij},
 \qquad q(A,B)=\min_{\bm\theta\in\Theta}\bm R^{\mathsf T}\bm V^{-1}\bm R .
 \label{eq:prof}
\end{equation}
Here $i$ and $j$ label frequency channels, $\delta_{ij}$ is the Kronecker delta, and $\mathsf T$ denotes transposition.
For noiseless data $q$ gives the increase in $\chi^2$ relative to an exact fit.
With a fixed foreground, $R_i$ reduces to the channel average of the transmitted 21 cm difference.

For the abundance test, the no-PBH model supplies the data.
At fixed birth mass and spin, we denote the trial population of abundance $f$ by $\mathrm{PBH}(f)$.
We define the 21 cm excess $\Delta T_{21}(\nu,f)=T_{21}(\nu,f)-T_{21}(\nu,0)$ and the test statistic $q_f=q(\mathrm{PBH}(f),0)$.
The external ceilings restrict the search range without adding a likelihood term.
We use $q_f=2.71$ as the nominal one-sided 95\% threshold for this test \cite{Cowan}.
The radio upper limit $f_{95}$ is the lowest crossing above which $q_f$ stays at or above threshold for all tested abundances up to $f_{\rm joint}$.
A ratio $f_{95}/f_{\rm joint}<1$ indicates a tighter abundance limit.
We interpolate between sampled abundances only for the fixed-foreground limit.

For the spin test, a rapidly rotating Kerr population $K$ supplies the data.
Among Kerr targets that satisfy the combined ceiling, we select those with $q(0,K)\geq2.71$ after fitting the foreground, corresponding to a nominal one-sided 95\% rejection of the no-PBH null hypothesis \cite{Cowan}.
This criterion tests for heating relative to the no-PBH model.
With a fixed foreground, $q(0,K)=q(K,0)$.
When fitting the foreground, we vary the transmission only for the trial model.
We therefore evaluate $q(0,K)$ directly.

We then fit a Schwarzschild population $S$ with fixed birth mass $M_{\rm S}$ and abundance $f_{\rm S}$ to the same Kerr data.
Both fits use the same foreground model and covariance, with the foreground parameters refitted independently under each hypothesis.
We apply the Galactic tests separately to $S$ and $K$, and a population passes if it satisfies both $f\leq f_{\rm EG+halo}$ and the 511~keV criterion in the Appendix.
If $q(S,K)<1$, the Schwarzschild spectrum lies within $1\sigma$ ($\Delta\chi^2<1$) of the Kerr data; one such fit suffices to demonstrate the degeneracy, since $q(S,K)$ bounds the minimum over all allowed Schwarzschild populations from above.


\section{Results}\label{sec:results}


\subsection{Sensitivity to evaporation heating}
Before Galactic absorption, the no-PBH spectrum reaches a minimum of $-40.2\,\mathrm{mK}$ at $16.4\,\mathrm{MHz}$.
At higher redshifts, Compton scattering reduces the fractional temperature contrast between the gas and the CMB.
At lower redshifts, collisions become too infrequent to keep $T_s$ close to $\Tgas$ \cite{Loeb04}.

\begin{figure}[!htbp]
\centering
\includegraphics[width=.97\linewidth]{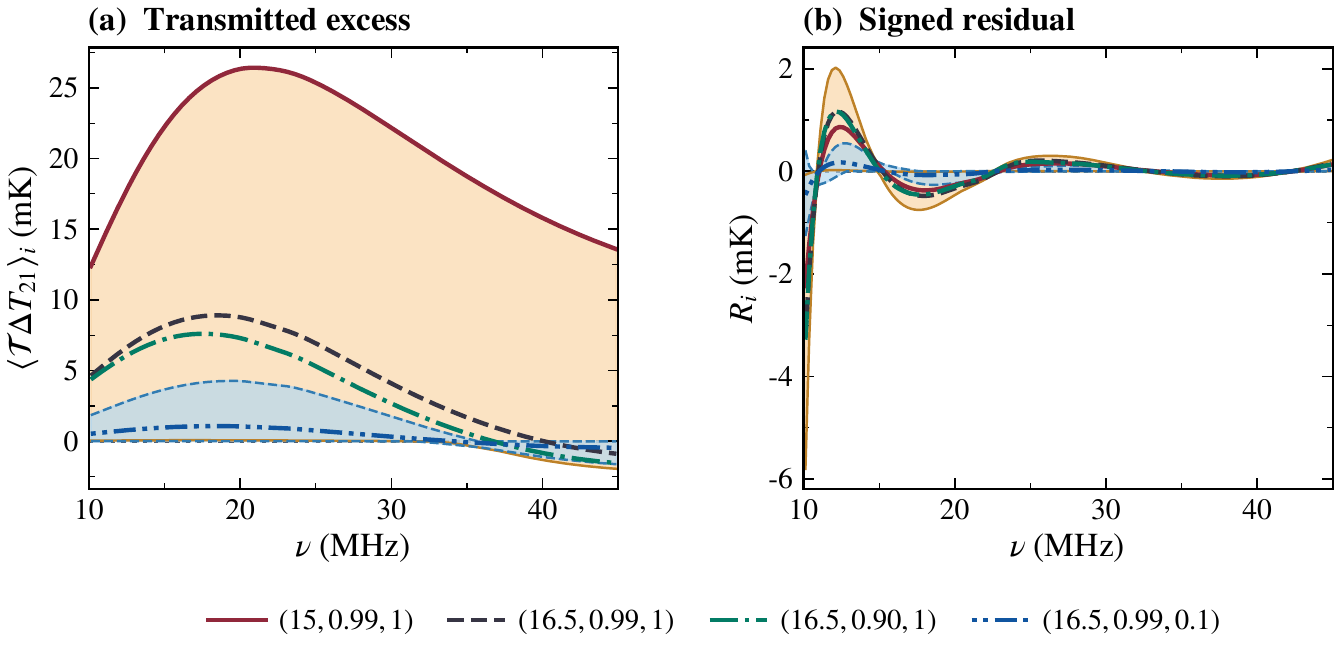}
\caption{Effect of PBH evaporation on the 21 cm monopole from 10 to 45 MHz.
(a) Channel average of the transmitted excess $\mathcal T\,\Delta T_{21}$.
(b) Signed residual $R_i$ after fitting the five-parameter foreground for each PBH model to no-PBH data assuming 1000 live hours.
At each frequency the shading spans the minimum and maximum over the monochromatic grid with $\ai\geq0.90$.
Solid orange boundaries denote $f=f_{\rm joint}$ and dashed blue boundaries denote $f=0.1f_{\rm joint}$.
The legend gives $(\log_{10}(\Ms/\mathrm{g}),\ai,f/f_{\rm joint})$ for each example.
Dotted lines mark zero.}\label{fig:heating}
\end{figure}

Evaporation can fill much of this trough.
Figure~\ref{fig:heating}(a) shows the transmitted excess $\langle\mathcal T\,\Delta T_{21}\rangle_i$ relative to the no-PBH spectrum.
At the combined ceiling, the examples compare the lowest birth mass with the logarithmic midpoint of the mass range, where we show both ends of the rapid rotation range; for $\ai=0.99$ at this mass, a tenfold reduction in $f$ illustrates the effect of abundance alone.
For $\Ms=10^{15}\,\mathrm g$, $\ai=0.99$, and $f=f_{\rm joint}$, the excess peaks at $26\,\mathrm{mK}$ near 21 MHz and remains positive throughout the band, weakening the absorption while keeping $T_s$ below $T_\gamma$.

When heating is weaker, stronger coupling can deepen the absorption near the upper band edge.
The transmitted excess changes sign near 40 MHz for $\Ms=10^{16.5}\,\mathrm g$, $\ai=0.99$, and $f=f_{\rm joint}$.
The gas at these lower redshifts remains colder than the CMB.
Warming the gas increases the rate of spin de-excitation in hydrogen collisions \cite{Zygelman05,Furl06}.
These collisions and the additional Ly$\alpha$ photons couple $T_s$ more strongly to $\Tgas$ \cite{Field58,Hirata06,Koivu}.
Near 45 MHz this stronger coupling outweighs the loss of temperature contrast.

Changes in the foreground can mimic a broad change in the absorption profile \cite{Mondal,Yoshiura}.
The foreground fit therefore absorbs much of the transmitted excess [Fig.~\ref{fig:heating}(b)].
The largest residuals occur at low frequencies, where the bright sky also produces the largest thermal noise [Eq.~\eqref{eq:noise}].
\FloatBarrier

\begin{figure}[!htbp]
\centering
\includegraphics[width=.99\linewidth]{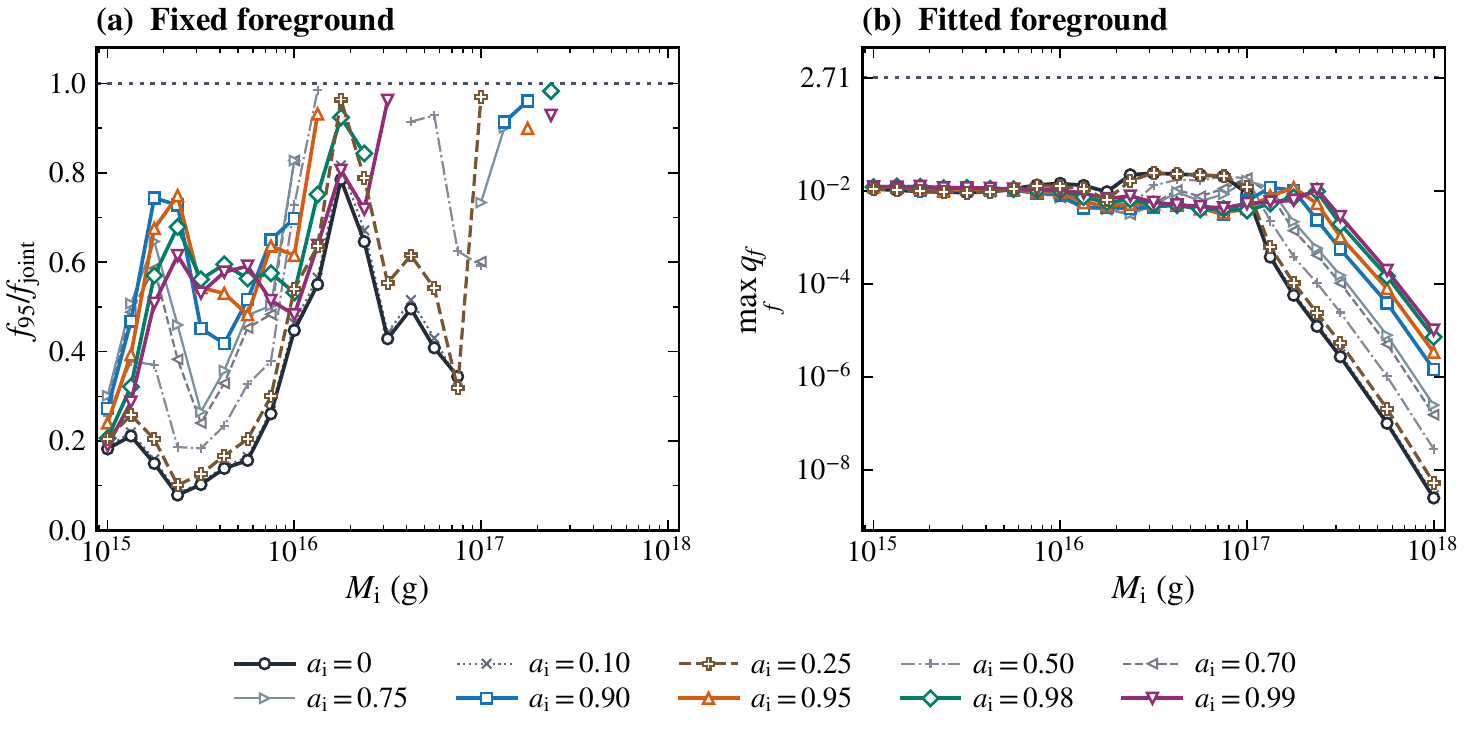}
\caption{Sensitivity to PBH abundance from 10 to 45 MHz for 1000 live hours.
(a) Radio limit relative to the combined ceiling for a fixed foreground.
A missing point means that the radio limit does not improve on the combined ceiling.
(b) Largest $q_f$ over sampled abundances up to $f_{\rm joint}$ after fitting the five-parameter foreground.
Lines connect adjacent sampled masses at each birth spin.
Dotted horizontal lines mark $f_{95}/f_{\rm joint}=1$ in (a) and $\max_f q_f=2.71$ in (b).}\label{fig:limits}
\end{figure}

With the foreground fixed, the radio observation can tighten the combined abundance bound [Fig.~\ref{fig:limits}(a)].
At fixed birth mass and abundance, a higher birth spin can increase the heating rate \cite{Saha,Cang22}.
The radio threshold can then be reached at a smaller abundance.
Rapid rotation also enhances photon emission \cite{Page2}.
If the photon ceiling tightens faster than the radio limit, $f_{95}/f_{\rm joint}$ rises even as $f_{95}$ falls.
At high birth masses, where $k_{\rm B}T_{\rm H}$ approaches or falls below $m_e c^2$, the threshold approximation for electron emission limits the accuracy of the radio forecast, whereas the spin test near $\Ms\sim10^{15}\,\mathrm{g}$ in Sec.~\ref{sec:spin} lies well in the relativistic regime.

With a fitted foreground, even the largest $q_f$ on the grid falls well below 2.71 [Fig.~\ref{fig:limits}(b)].
The maximum is 0.024 at $\Ms=10^{16.5}\,\mathrm g$, $\ai=0.25$, and $f=f_{\rm joint}$.
The five-parameter fit thus removes the gain in sensitivity seen in panel (a).
\FloatBarrier


\subsection{Spin evolution and the photon ceiling}\label{sec:ordering}
The radio limit and the photon ceiling weight different epochs of the same evaporation history.
The reference band probes hydrogen at $31\lesssim z\lesssim141$.
On this grid, more than $99\%$ of the extragalactic intensity in each energy bin that sets $f_\gamma$ comes from $z\leq5$.
At higher redshifts, these bins probe the faint high-energy tail of the spectrum because the emission energy is $(1+z)E_0$.

To measure the effect of evolution on the extragalactic photon ceiling, we compare two calculations of Eq.~\eqref{eq:igrb}.
The baseline ceiling $f_\gamma^{\rm evol}=f_\gamma$ uses $M(z)$ and $a(z)$.
For $f_\gamma^{\rm fr}$ we freeze both quantities at birth in this integral alone.
The heating calculation always uses the evolving spectrum.

\begin{figure}[!htbp]
\centering
\includegraphics[width=.98\linewidth]{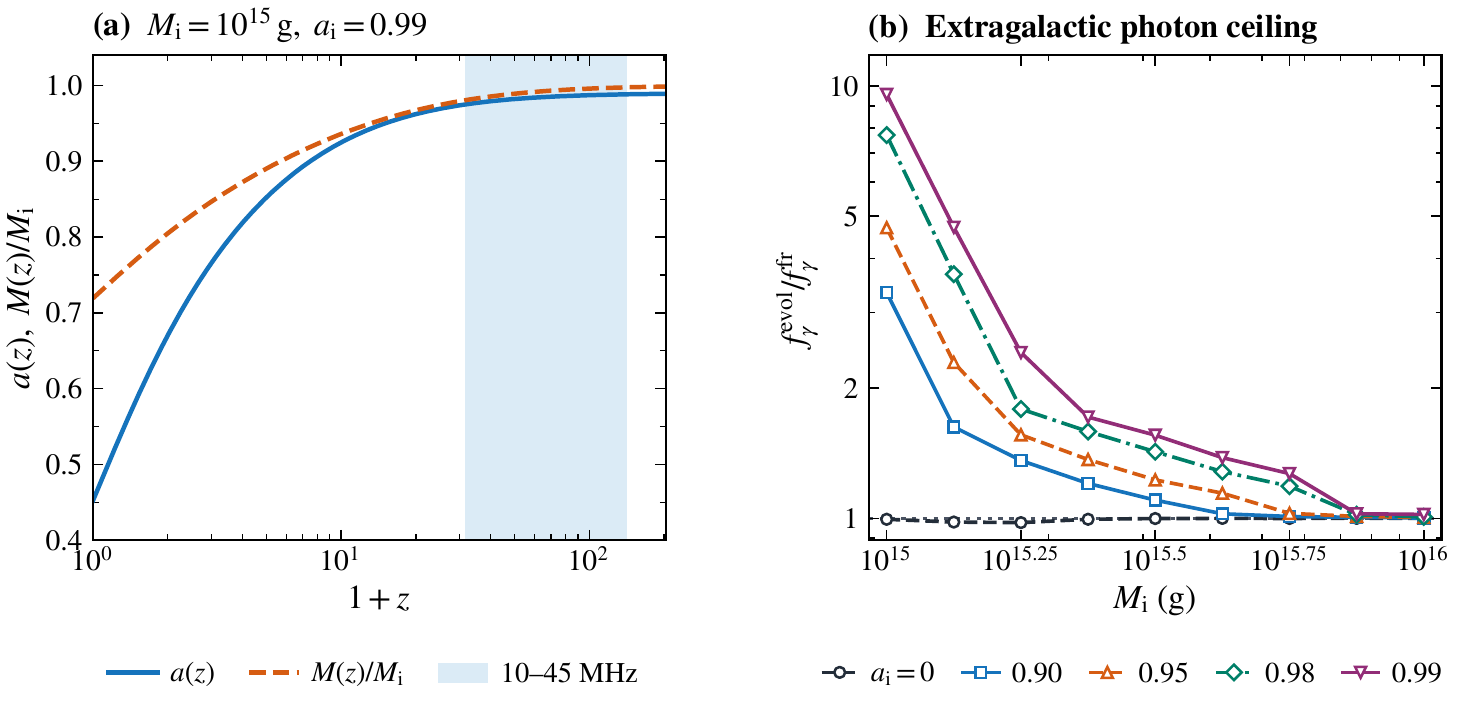}
\caption{Effect of mass and spin evolution on the extragalactic photon ceiling.
(a) Dimensionless spin $a(z)$ and mass ratio $M(z)/\Ms$ at the lowest birth mass and highest birth spin on the grid.
The curves extend from today to the redshift probed at 7 MHz.
Shading marks the 10 to 45 MHz band.
(b) Ratio of the extragalactic photon ceilings for evolving and frozen spectra.
For $\ai=0$ only mass loss changes the spectrum.
The dotted line marks unity.}\label{fig:igrb}
\end{figure}

A PBH born with $\Ms=10^{15}\,\mathrm g$ and $\ai=0.99$ retains a spin of 0.975 at $z=31$.
By today its spin has fallen to 0.453 [Fig.~\ref{fig:igrb}(a)].
The loss of angular momentum reduces the enhancement of photon emission at late times \cite{Page2,GammaPBH}.

Evolution has its largest effect on the photon ceiling between $10^{15}$ and $10^{16}\,\mathrm g$ [Fig.~\ref{fig:igrb}(b)].
At fixed birth spin, more massive PBHs evolve more slowly \cite{Cang22}.
For $\ai=0$ and all rapidly rotating populations, the ratio $f_\gamma^{\rm evol}/f_\gamma^{\rm fr}$ differs from unity by less than $0.4\%$ at higher masses on this grid.
At $\Ms=10^{15}\,\mathrm g$ the ratio is close to unity for $\ai=0$ and rises to 9.6 for $\ai=0.99$.
In the latter case the fixed-foreground radio limit falls between the two ceilings, $f_\gamma^{\rm fr}=5.6\times10^{-9}< f_{95}\simeq1.0\times10^{-8}< f_\gamma^{\rm evol}=5.3\times10^{-8}$.
Freezing the mass and spin at birth would therefore reverse the ordering and miss the parameter range where the fixed-foreground radio limit improves on the photon ceiling.
\FloatBarrier


\subsection{Detecting heating and identifying rotation}\label{sec:spin}
We now consider $10^5$ live hours from 7 to 50 MHz.
The longer exposure reduces thermal noise, and the wider band samples more of the absorption profile.
With the five-parameter foreground fit, some Kerr spectra reach $q(0,K)\geq2.71$.
We then identify the subset that the fixed Schwarzschild population can reproduce within the noise.

We illustrate the spin test at the highest birth spin on the grid, $\ai=0.99$.
Among the detectable Kerr targets at this spin that pass both Galactic tests, we choose the one with the lowest abundance.
This selection gives $\Ms=10^{15.125}\,\mathrm g$ and $f\simeq1.615\times10^{-8}$.

At the same birth mass, a Schwarzschild PBH evolves to $M_0=1.31\times10^{15}\,\mathrm g$.
At this mass the 511~keV line gives $f_0\lesssim7.1\times10^{-8}$ \cite{GalErr}.
To compensate for the lower power per PBH, we choose $f_{\rm S}\simeq6.46\times10^{-8}$, four times the abundance of the selected Kerr target; at equal birth mass, this gives four times as many PBHs per unit volume [Eq.~\eqref{eq:source}].
The corresponding present dark matter fraction $f_0\simeq6.36\times10^{-8}$ lies below this limit.
We keep this population fixed across all Kerr targets and refit only the foreground parameters.

\begin{figure}[!htbp]
\centering
\includegraphics[width=.85\linewidth]{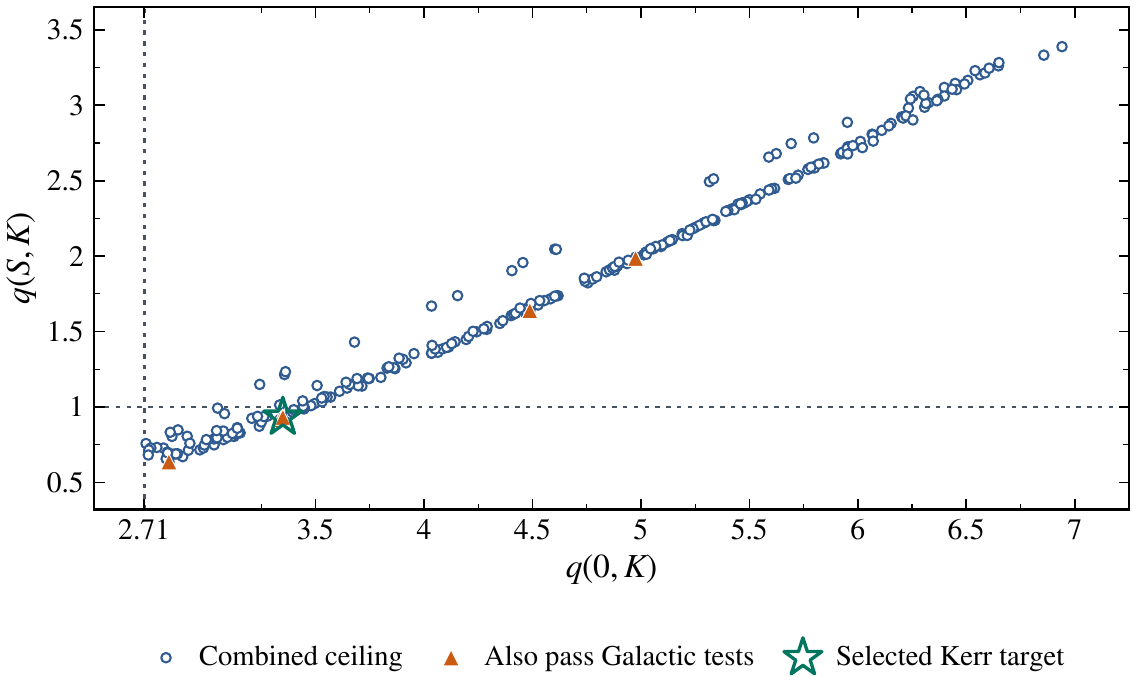}
\caption{Fits to rapidly rotating ($\ai\geq0.90$) Kerr spectra from 7 to 50 MHz for $10^5$ live hours.
Circles show Kerr targets with $q(0,K)\geq2.71$ under the combined ceiling.
Triangles mark targets that also pass the Galactic tests.
The star marks the selected Kerr target.
We use the same Schwarzschild population with $M_{\rm S}=10^{15.125}\,\mathrm g$ and $f_{\rm S}\simeq6.46\times10^{-8}$ for every fit.
Dotted lines mark the heating threshold $q(0,K)=2.71$ and the matching criterion $q(S,K)=1$.}\label{fig:spinmass}
\end{figure}

Figure~\ref{fig:spinmass} shows that the Schwarzschild population reproduces some of the detectable Kerr signals within the noise.
Targets that pass the Galactic tests lie on both sides of $q(S,K)=1$.
For targets above this line, a different Schwarzschild mass or abundance could still give a closer fit.
\FloatBarrier

\begin{figure}[!htbp]
\centering
\includegraphics[width=\linewidth]{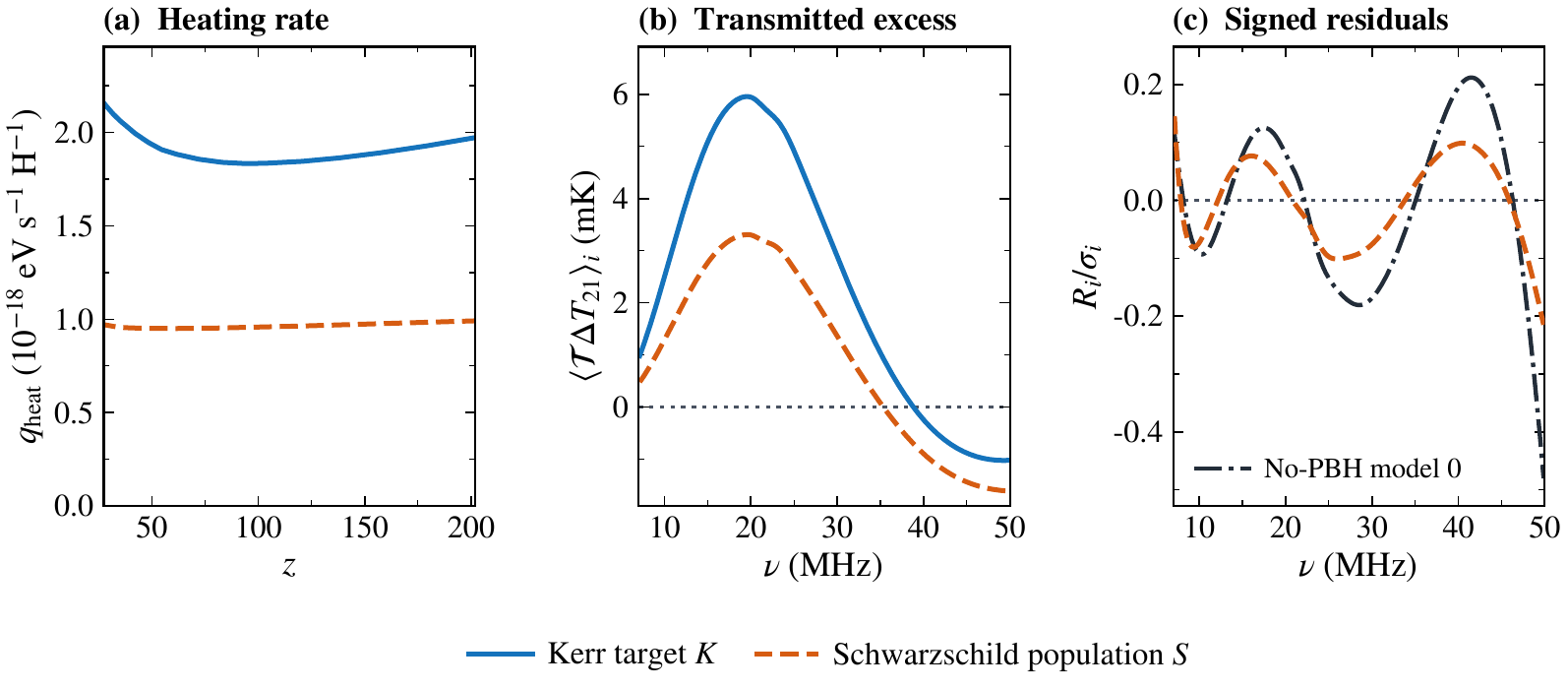}
\caption{Heating and 21 cm spectra at a common birth mass of $10^{15.125}\,\mathrm g$.
The starred Kerr target in Fig.~\ref{fig:spinmass} has $\ai=0.99$ and $f\simeq1.615\times10^{-8}$.
The Schwarzschild population has $f_{\rm S}\simeq6.46\times10^{-8}$.
(a) Heating rate per hydrogen nucleus over the redshift range probed from 7 to 50 MHz.
(b) Channel average of the transmitted excess.
(c) Signed residuals in units of thermal noise for $10^5$ live hours, whereas $q$ uses the full covariance $\bm V$ in Eq.~\eqref{eq:prof}.
We fit the foreground separately for the no-PBH model $0$ and the Schwarzschild population $S$, using the Kerr target $K$ as the data in both fits.}\label{fig:example}
\end{figure}

Throughout the redshift range in Fig.~\ref{fig:example}(a), the starred Kerr target heats the gas more strongly than the fixed Schwarzschild population.
The gas temperature responds to the accumulated heating [Eq.~\eqref{eq:thermal}].
Expansion and Compton scattering damp the contribution of earlier heat input \cite{Furl06,DH}.
Both transmitted excesses share a similar broad spectral shape that peaks near 20 MHz, differing mainly in amplitude [Fig.~\ref{fig:example}(b)].
At this epoch collisions still couple $T_s$ to the heated gas.
This coupling weakens as the gas expands \cite{Loeb04,Field58}.

With the foreground fixed, the difference between the two spectra gives $q(S,K)=30.7$.
Fitting the foreground absorbs most of this smooth difference and reduces $q(S,K)$ to 0.93.
The no-PBH fit to the same data gives $q(0,K)=3.35$.
The maximum of $|R_i|/\sigma_i$ is also larger for the no-PBH fit [Fig.~\ref{fig:example}(c)].
For this pair, even exact knowledge of the birth mass would leave the spin ambiguous.
\FloatBarrier


\section{Discussion and conclusions}\label{sec:discussion}
Near a birth mass of $10^{15}\,\mathrm g$, rapidly rotating PBHs can heat neutral hydrogen before losing much of their angular momentum.
The photons that set the abundance ceiling come mainly from later times.
Following the mass and spin evolution can therefore weaken the photon ceiling while preserving a large change in the dark-age absorption trough.

The radio foreground can mimic much of this broad spectral change.
In the reference observation from 10 to 45 MHz, a fixed foreground would allow a tighter abundance limit after 1000 live hours.
Fitting the five foreground parameters removes this gain.
A longer observation of $10^5$ live hours across 7 to 50 MHz can reveal a change in the absorption profile even after the fit.

These forecasts assume an achromatic beam and a single foreground spectrum for the observed sky.
A frequency-dependent beam mixes regions with different synchrotron spectra \cite{Anstey21}.
Galactic free-free absorption also varies across the sky \cite{Seitova22}.
Both effects can add spectral structure.
The extension to 50 MHz assumes negligible stellar radiation down to $z\simeq27.4$.
Gas clumping can also change the monopole \cite{ParkClump}.
Additional unmodeled spectral structure from these effects can reduce sensitivity to PBH heating and make spin discrimination more difficult.

Even under these idealized assumptions, a more abundant Schwarzschild population can reproduce a detectable Kerr signal at the same birth mass.
In our equal-mass comparison, both populations pass the Galactic photon and 511~keV tests.
The higher abundance partly compensates for the weaker emission per PBH, and the foreground fit absorbs most of the remaining spectral difference.
A heating signal alone can therefore leave the birth spin undetermined even when the birth mass is known.
Tighter independent bounds on the PBH abundance from diffuse photons or the 511~keV line could help break this degeneracy.


\section*{Data Availability}
The calculations use BlackHawk \cite{BH1,BH3,BH2}, Hazma \cite{Hazma}, and DarkHistory \cite{DH}.
We use the CMB response functions \cite{XuPC}, diffuse photon intensities \cite{Isatis,HEAO1,COMPTEL,EGRET,FermiLAT}, and a foreground model for the dark ages \cite{Yoshiura}.
The analysis scripts and data products supporting this paper are available at \url{https://github.com/hunt4dm/pbh-birth-spin-dark-ages-21cm-monopole}.

\section*{Conflicts of Interest}
The author declares no conflict of interest.

\section*{AI Use Disclosure}
DeepSeek V4.1 was used to assist with numerical code development and language editing of the manuscript.
The author directed its use, independently verified all code and text, and takes full responsibility for the content of this paper.


\appendix*
\section{CMB and Galactic abundance bounds}\label{app:source}

We use the principal components of the CMB response calculated with noise from the \Planck~143 GHz channel \cite{XuPC}.
For mode $k$ and species $j$, the signed response $e_{kj}$ depends on the total kinetic energy $2E_{\rm kin}$ of a photon pair or an electron-positron pair.
Electrons and positrons have the same response, so we evaluate their two terms using their combined spectrum.
Each particle carries weight $E$, including the rest energy released in annihilation.

We calibrate the projection at a total kinetic energy of 100 MeV for an electron-positron pair.
The ratio of the lifetime bound from the full likelihood to that from all principal components is $C=1.93/2.57$ \cite{XuPC}.
We use this calibration for all spectra.

The projected rate $\mathcal P_k$ has units of $\mathrm{s}^{-1}$.
We multiply the tabulated Fisher eigenvalues by $(10^{25}\,\mathrm{s})^2$ to obtain $\lambda_k$ in $\mathrm{s}^2$ \cite{XuPC}.
We compute the CMB ceiling $\widetilde f_{\rm CMB}$ before imposing the density bound and then apply $f\leq1$:
\begin{align}
 \mathcal P_k&=\frac{1}{\Ms c^2}\sum_{j=\gamma,e^-,e^+}
 \int \dd E\, E\,\frac{\dd^2N_j(E,\Ms,\ai)}{\dd E\,\dd t}\,e_{kj}(2E_{\rm kin}),\nonumber\\
 \widetilde f_{\rm CMB}&=\frac{2}{C\sqrt{\sum_k\lambda_k\mathcal P_k^2}},
 \qquad f_{\rm CMB}=\min(1,\widetilde f_{\rm CMB}).
 \label{eq:cmbcap}
\end{align}
The numerator 2 gives an approximate two-standard-deviation ceiling.
On this grid $f_{\rm joint}/\widetilde f_{\rm CMB}\leq0.55$.
The CMB estimate therefore leaves the photon and density bounds unchanged.

For the Galactic photon intensity we assume that PBHs trace the halo density $\rho(r)=\rho_s/[v(1+v)^2]$, where $r$ is the Galactocentric radius and $v=r/r_s$ \cite{NFW}, with scale radius $r_s=9.98\,\mathrm{kpc}$ and scale density $\rho_s=2.2\times10^{-24}\,\mathrm{g\,cm^{-3}}$~\cite{Iguaz}.
The column density is smallest toward the Galactic anticenter, where its minimum $D_{\min}$ is the integral of $\rho(r)$ from the Sun's Galactocentric radius of $8.34\,\mathrm{kpc}$ \cite{Karukes} to infinity.
We add the corresponding photon intensity $fD_{\min}[\dd^2N_\gamma/(\dd E\,\dd t)]_{z=0}/(4\pi\Ms)$ to the extragalactic intensity in Eq.~\eqref{eq:igrb}, and applying the bin limits in Eq.~\eqref{eq:gamma-cap} to the sum gives $f_{\rm EG+halo}$.

The 511~keV line traces positrons that thermalize before annihilation.
We use the limits for the fiducial propagation model \cite{GalErr}.
For Schwarzschild PBHs we interpolate the corrected monochromatic limit in $\log M_0$ and $\log f_0$.

For Kerr targets we use a sufficient test that requires no interpolation in spin.
The present positron source per unit dark matter mass is $(f/\Ms)[\dd^2N_{e^+}/(\dd E\,\dd t)]_{z=0}$.
We use the positron spectra for present spins 0 and 0.9999 at a present mass of $10^{15}\,\mathrm g$ \cite{GalSPI}.
This is the lowest available reference mass above the evaporation cutoff.
Each reference source uses the corresponding corrected abundance limit \cite{GalErr}.

For a fixed halo and propagation model, the line intensity is a positive linear function of the source.
The one-sided statistic \cite{GalSPI} is convex and nondecreasing in each intensity bin.
The arithmetic mean of the two reference sources therefore satisfies the bound.
A Kerr target passes this 511~keV test if its source does not exceed this mean at any sampled positron energy in the reference range.
Failing this test does not exclude a target.


\end{document}